\pdfoutput=1
\documentclass[aps,prx,twocolumn,superscriptaddress,nofootinbib]{revtex4-2}
\usepackage[T1]{fontenc}
\usepackage[utf8]{inputenc}
\usepackage{newtxtext,newtxmath}
\usepackage{graphicx}
\usepackage{enumitem}
\usepackage{microtype}
\usepackage[colorlinks=true,allcolors=blue!50!black]{hyperref}
\usepackage{xcolor}
\hypersetup{pdftitle={A polaronic four-level route to thresholdless gain in colloidal quantum dots},pdfauthor={Davide Zenatti, Priya Nagpal, Dmitry Dirin, Rui Tao, Maksym V. Kovalenko, Patanjali Kambhampati}}
\makeatletter
\renewcommand{\figurename}{Fig.}\renewcommand{\thefigure}{\arabic{figure}}
\def\fnum@figure{\textbf{\figurename~\thefigure}}
\def\@caption@fignum@sep{\textbf{ $|$ }}
\makeatother
\newcommand{\heading}[1]{\par\addpenalty{-300}\vspace{14pt plus 4pt minus 2pt}{\centering\bfseries #1\par}\nobreak\vspace{6pt plus 1pt}}
\begin{document}
\title{A polaronic four-level route to thresholdless gain in colloidal quantum dots}
\author{Davide Zenatti}
\affiliation{Department of Chemistry, McGill University, Montréal, Québec H3A 0B8, Canada}
\author{Priya Nagpal}
\affiliation{Department of Chemistry, McGill University, Montréal, Québec H3A 0B8, Canada}
\author{Dmitry Dirin}
\affiliation{Institute of Inorganic Chemistry, Department of Chemistry and Applied Biosciences, ETH Zürich, 8093 Zürich, Switzerland}
\author{Rui Tao}
\affiliation{Institute of Inorganic Chemistry, Department of Chemistry and Applied Biosciences, ETH Zürich, 8093 Zürich, Switzerland}
\author{Maksym V. Kovalenko}
\affiliation{Institute of Inorganic Chemistry, Department of Chemistry and Applied Biosciences, ETH Zürich, 8093 Zürich, Switzerland}
\affiliation{Empa, Swiss Federal Laboratories for Materials Science and Technology, 8600 Dübendorf, Switzerland}
\author{Patanjali Kambhampati}
\thanks{Correspondence to Patanjali Kambhampati (\href{mailto:pat.kambhampati@mcgill.ca}{pat.kambhampati@mcgill.ca}).}
\affiliation{Department of Chemistry, McGill University, Montréal, Québec H3A 0B8, Canada}

\begin{abstract}
A dilute population of excitons can amplify light if the unexcited quantum dots are transparent at the emission energy. Here we compare the onset and strength of optical gain in neutral CsPbBr\textsubscript{3} colloidal quantum dots. In CsPbBr\textsubscript{3}, resonant excitation bleaches the band edge promptly, and gain on its red flank develops within 60 fs. We attribute the rapid emergence of gain to relaxation of the exciton and its surrounding lattice, which separates absorption from emission in a vibronic four-level cycle. The fitted transparency threshold is 0.045 excitons per dot in CsPbBr\textsubscript{3}, compared with approximately one in CdSe-based dots, yet the peak effective stimulated-emission cross section reaches about 20\% of the respective band-edge absorption cross section in both materials. A model constrained by the Einstein relations relates this threshold difference to the identity of the lower laser level and shows how absorption into biexcitons can limit gain even in a singly excited dot. These two spectral conditions identify where a low threshold can coexist with strong amplification.
\end{abstract}
\maketitle

An ensemble of quantum dots amplifies light when stimulated emission overcomes absorption at the same photon energy. In the original optical gain experiments in  CdSe colloidal quantum dots\textsuperscript{\hyperlink{ref.1}{1}}, amplification required multiexciton populations. Decades of subsequent work brought the threshold in neutral dots towards one exciton per dot and extended gain lifetimes by slowing Auger decay \textsuperscript{\hyperlink{ref.2}{2}-\hyperlink{ref.12}{12}}.

Lead-halide perovskite dots \textsuperscript{\hyperlink{ref.13}{13}-\hyperlink{ref.16}{16}} offer a promising route for improving the underlying  processes which govern optical gain efficiency in colloidal quantum dots (CQD). Low-fluence amplified spontaneous emission established their performance as gain media \textsuperscript{\hyperlink{ref.17}{17}}, albeit without obtaining an exciton occupancy threshold or a stimulated emission cross section. Polarization-resolved transient absorption established sub-single-exciton gain in perovskite dots, distinguished stimulated emission from competing biexciton absorption and assigned the redshifted emission to self-trapped excitons. Both emission bands appeared within the 300-fs instrument response, leaving unresolved how rapidly lattice relaxation establishes gain after band-edge excitation\textsuperscript{\hyperlink{ref.18}{18}}. These observations raise a question about the optical cycle itself. When does an exciton prepared at the band edge acquire gain, and which optical transitions still absorb at the emission energy?

Here we show how lattice dynamics opens a four-level route to thresholdless optical gain in neutral colloidal quantum dots. In CsPbBr\textsubscript{3}, net gain develops within 60 fs of resonant band-edge excitation. We attribute its onset to polaron formation, which allows emission to terminate in a vibrationally excited ground-state level. CsPbBr\textsubscript{3} reaches transparency at 0.045 excitons per dot, 22-fold below the single exciton threshold of electronic three-level CdSe/CdS/ZnS dots. Both reach a peak effective stimulated-emission cross section of about 20\% of their respective band-edge absorption cross sections. An Einstein relations constrained model places colloidal dots between electronic three-level and vibronic four-level limits. Either regime can yield strong or weak gain per exciton, depending on the overlap between stimulated emission and absorption into the biexciton manifold.

\heading{Electronic and vibronic routes to gain}

\begin{figure*}[t]
\centering
\includegraphics[width=0.96\textwidth]{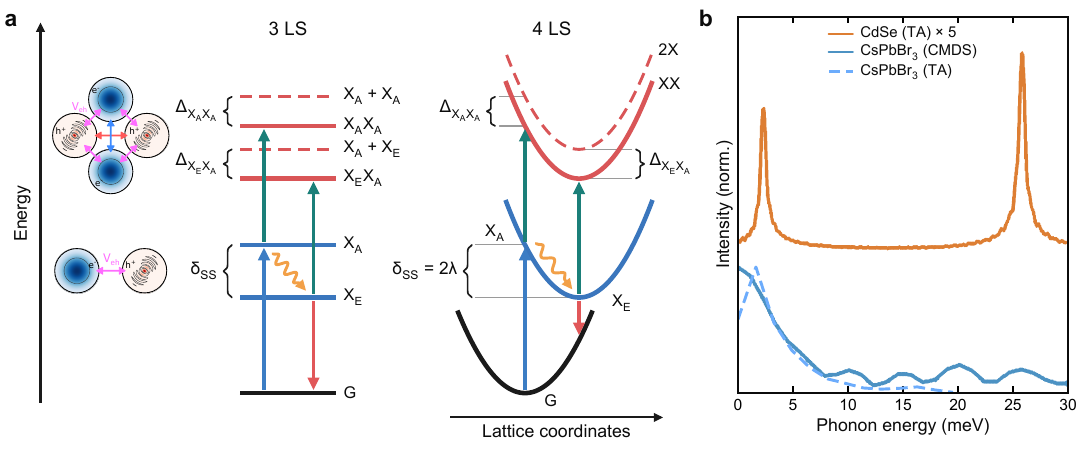}
\caption{\textbf{Electronic and vibronic routes to optical gain. a,} Electronic three-level and vibronic four-level schemes for the band-edge exciton and biexciton manifolds. Blue, red and green arrows denote ground-state absorption, stimulated emission and ESA, respectively. Orange arrows show relaxation from \textit{X}\textsubscript{A} to \textit{X}\textsubscript{E}. Dashed red lines give the unbound two-exciton references for \textit{X}\textsubscript{A}\textit{X}\textsubscript{A} and \textit{X}\textsubscript{E}\textit{X}\textsubscript{A}. For displaced harmonic surfaces of equal curvature, the vibronic Stokes shift is $\delta_{\mathrm{SS}}=2\lambda$, where \textit{$\lambda$} is the reorganization energy. \textbf{b,} Fourier spectra of coherent phonons in 3.9-nm CdSe-based dots (orange, transient absorption, scaled by five) and 18-nm CsPbBr\textsubscript{3} dots (solid blue, coherent multidimensional spectroscopy, and dashed blue, transient absorption).}
\end{figure*}

Both the exciton and the biexciton comprise manifolds of Coulomb-correlated states \textsuperscript{\hyperlink{ref.12}{12}, \hyperlink{ref.19}{19}-\hyperlink{ref.21}{21}}. Electronic fine structure and phonon progressions distribute oscillator strength across the spectrum (Fig. 1a). The initially prepared exciton \textit{X}\textsubscript{A} can absorb a second photon to reach \textit{X}\textsubscript{A}\textit{X}\textsubscript{A}. After relaxation to \textit{X}\textsubscript{E}, the corresponding excited-state absorption (ESA) reaches \textit{X}\textsubscript{E}\textit{X}\textsubscript{A}. The two biexciton configurations can have different binding energies. The energy of the \textit{X}\textsubscript{E} $\rightarrow$ \textit{X}\textsubscript{E}\textit{X}\textsubscript{A} transition determines where ESA competes with stimulated emission from the relaxed dot.

The lower laser level distinguishes the two cycles in Fig. 1a. In the electronic three-level description of the CdSe-based dots \textsuperscript{\hyperlink{ref.22}{22}-\hyperlink{ref.25}{25}}, relaxation within the exciton fine structure produces a Stokes shift, and emission returns the dot to the same ground state from which absorption begins. In the proposed vibronic cycle in CsPbBr\textsubscript{3}, lattice relaxation displaces the emitting configuration along a nuclear coordinate. Emission then leaves the electronic ground state vibrationally excited. Subsequent vibrational relaxation can empty this lower level, suppressing reabsorption at the emission energy.

Coherent-phonon spectra distinguish the lattice responses (Fig. 1b). The 3.9-nm CdSe-based dots show resolved acoustic and optical modes near 2 and 26 meV. In 18-nm CsPbBr\textsubscript{3} cubes, transient absorption and coherent multidimensional spectroscopy both show a broad response concentrated at low energies. The reference photoluminescence calculations represent these two coupling regimes with Huang--Rhys factors of 0.03 for CdSe and 1.0 for CsPbBr\textsubscript{3} (Methods).

\heading{Gain at low exciton occupancy}

\begin{figure*}[t]
\centering
\includegraphics[width=0.80\textwidth]{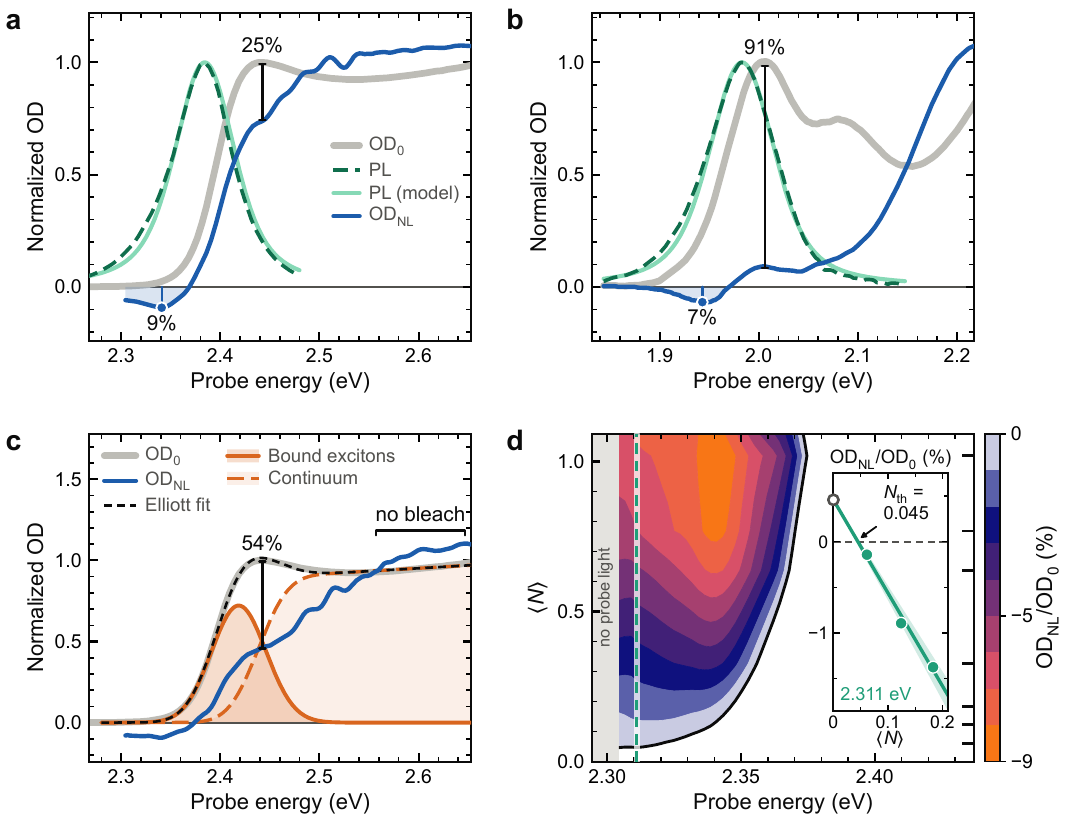}
\caption{\textbf{Gain below one exciton per dot in CsPbBr}\textbf{\textsubscript{3}}\textbf{. a,b,} Unpumped (grey) and pumped (blue) optical densities of 18-nm CsPbBr\textsubscript{3} CQD (a) and 3.9-nm CdSe/CdS/ZnS CQD (b). Green curves show measured (dashed) and modelled (solid) photoluminescence. A 25\% band-edge bleach accompanies 9\% peak net gain in CsPbBr\textsubscript{3}. A 91\% bleach accompanies 7\% gain in the CdSe-based sample. Peak gain is expressed relative to the unpumped band-edge peak. \textbf{c,} Elliott decomposition of the CsPbBr\textsubscript{3} linear absorption into bound-exciton and continuum contributions. Pumping gives a 54\% band-edge bleach and leaves residual continuum absorption. \textbf{d,} For 6.9-nm CsPbBr\textsubscript{3} dots, normalized pumped optical density versus probe energy and mean occupancy. Negative values indicate net gain. The inset shows the 2.311-eV cut and low-occupancy fit. The first resolved gain point lies near 0.06 excitons per dot and the fitted material transparency is 0.045. The transient spectra are obtained at 500 fs.}
\end{figure*}

At 1 ps after resonant excitation, the pumped optical density OD\textsubscript{NL} is the sum of the unpumped optical density OD\textsubscript{0} and the pump-induced change $\Delta$OD. Negative OD\textsubscript{NL} identifies net amplification. In 18-nm CsPbBr\textsubscript{3} CQD, a 25\% bleach at the band-edge peak accompanies gain on the red flank, near 2.34 eV, equal to 9\% of the unpumped band-edge optical density (Fig. 2a). In 3.9-nm CdSe-based dots, a 91\% bleach accompanies 7\% gain on the same scale (Fig. 2b). Most of the band-edge absorption in CsPbBr\textsubscript{3} therefore survives at an excitation density that already supports red-edge gain.

Residual absorption shapes the spectral window for amplification. An Elliott-model \textsuperscript{\hyperlink{ref.26}{26}} fit to the linear spectrum places the onset of continuum absorption within the bound-exciton resonance in CsPbBr\textsubscript{3} (Fig. 2c). Pumping bleaches the band-edge peak by 54\%, while absorption persists in the higher-energy continuum. Where the continuum overlaps stimulated emission, it attenuates the measured gain. The remaining excitonic response also includes loss to biexciton ESA.

The occupancy required for transparency varies with probe energy (Fig. 2d). In 18-nm CsPbBr\textsubscript{3} CQD, gain first appears on the red flank and extends towards the band edge as the mean occupancy $\langle$\textit{N}$\rangle$ increases. At 2.311 eV, net gain is resolved at $\langle$\textit{N}$\rangle$ $\approx$ 0.06. A fit to the low-occupancy data gives a zero crossing at \textit{N}\textsubscript{th} $\approx$ 0.045 excitons per dot. We compare this fitted material threshold with the CdSe-based value of 1.00 exciton per dot \textsuperscript{\hyperlink{ref.22}{22}-\hyperlink{ref.25}{25}}. The estimated peak effective stimulated-emission cross sections, after normalization to the respective peak band-edge absorption cross sections, are both about 0.20. These cross sections describe gain per excited dot. The 9\% and 7\% values in Fig. 2a,b describe the net optical density of a partially excited ensemble.

\heading{Gain develops during exciton relaxation}

\begin{figure*}[t]
\centering
\includegraphics[width=0.80\textwidth]{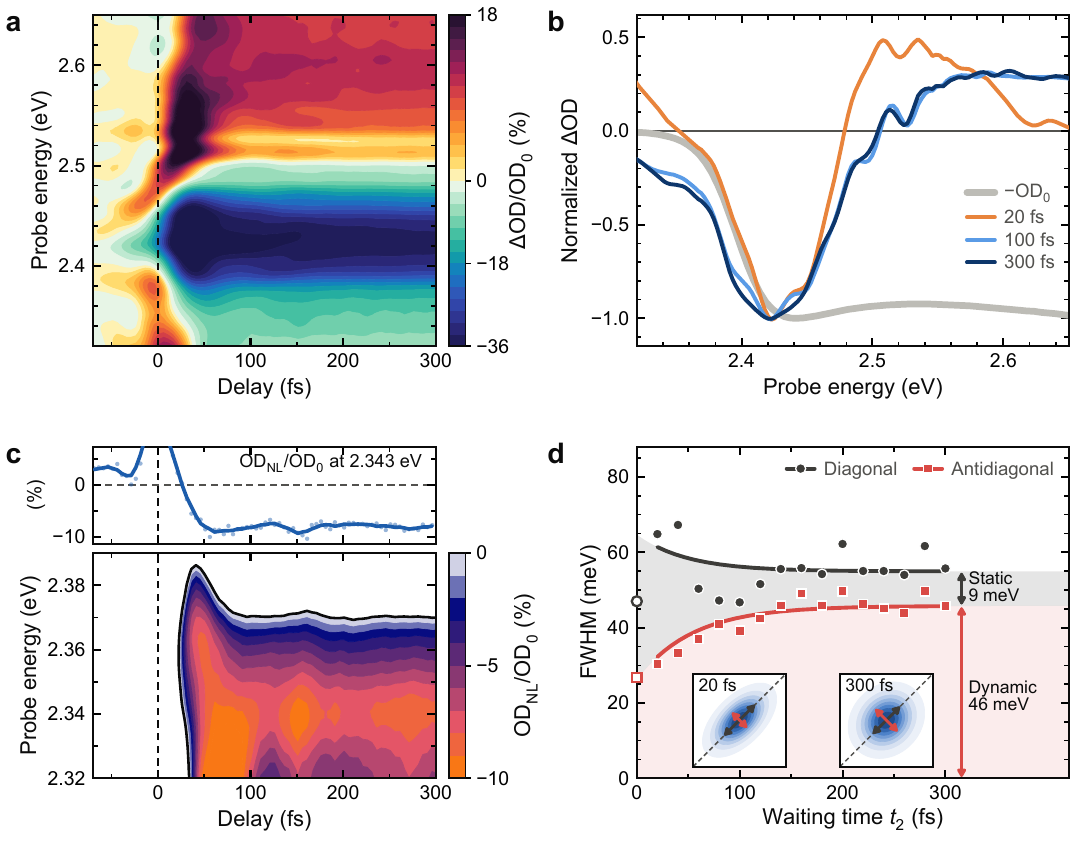}
\caption{\textbf{Ultrafast development of gain in CsPbBr}\textbf{\textsubscript{3}}\textbf{. a,} Normalized transient absorption after resonant band-edge excitation at $\langle$\textit{N}$\rangle$ = 0.62. \textbf{b,} Normalized spectra at 20 fs (orange), 100 fs (light blue) and 1 ps (dark blue), overlaid with the inverted linear absorption (grey). \textbf{c,} Normalized pumped optical density at the red edge and kinetic trace at 2.343 eV. The dashed lines denote zero delay and, in the trace, transparency. The trace crosses zero near 30 fs and approaches $-$8\% by 60 fs. \textbf{d,} Diagonal (black circles) and antidiagonal (red squares) full widths at half-maximum of the exciton resonance versus waiting time in coherent multidimensional spectroscopy on 18-nm cubes at 300 K. The linewidth traces are adapted from Ghosh et al. (2025). Insets show the line shapes and measurement directions at 20 and 400 fs. The late antidiagonal width is about 46 meV and the difference between the widths is about 9 meV.}
\end{figure*}

Resonant pumping prepares the lowest absorbing exciton without a hot-exciton cooling step. In 18-nm CsPbBr\textsubscript{3} CQD at $\langle$\textit{N}$\rangle$ = 0.62, the band-edge bleach near 2.42 eV appears within the 20-fs instrument response and a short-lived induced absorption appears on the red flank (Fig. 3a). The normalized transient spectrum changes substantially between 20 and 100 fs. By 100 fs it closely matches the spectrum at 300 fs (Fig. 3b).

The red flank after relaxation follows the inverted linear absorption closely. A strong ESA transition displaced well into this window would distort the bleach or produce a positive band. The line shapes thus constrain the contribution of such a transition. The induced absorption above 2.5 eV lies outside the gain window and its microscopic assignment remains open. Biexciton photoluminescence samples a different configuration, \textit{X}\textsubscript{E}\textit{X}\textsubscript{E}. Its binding energy alone cannot locate the ESA out of \textit{X}\textsubscript{E}. The initial biexciton binding energy \textit{X}\textsubscript{A}\textit{X}\textsubscript{A} is 0 meV and the final binding energy \textit{X}\textsubscript{E}\textit{X}\textsubscript{A} is 55 meV.

The absolute pumped optical density separates the appearance of gain from the initial bleach. At 2.343 eV, the signal crosses zero about 30 fs after excitation and reaches approximately $-$8\% on the normalized scale by 60 fs (Fig. 3c). Gain persists through the 500-fs window shown and remains approximately constant to 5 ps in a longer scan. Independent measurements on 18-nm CsPbBr\textsubscript{3} CQD give a timescale for the evolving exciton environment by polaron formation dynamics. In the coherent multidimensional spectra \textsuperscript{\hyperlink{ref.27}{27}, \hyperlink{ref.28}{28}}, the antidiagonal width grows from about 27 to 46 meV over the first 150--200 fs and plateaus about 9 meV below the diagonal width (Fig. 3d). Across the two sizes, the gain develops on the early part of the timescale over which the linewidth evolves. We associate the opening of the emitting transition with polaron formation during lattice relaxation\textsuperscript{\hyperlink{ref.27}{27}-\hyperlink{ref.31}{31}}.

\heading{Spectral conditions for efficient gain}

We calculated the gain spectra with a spin--boson Hamiltonian. We represented electronic fine structure by a Gaussian width and exciton--phonon coupling by an effective mode whose energy and Huang--Rhys factor determine the Franck--Condon progression. The Einstein relations constrain reciprocal absorption and stimulated-emission strengths. We assumed equal integrated strengths for stimulated emission (SE) and biexciton ESA (Supplementary Information, sections 1--3 and 7).

\begin{figure*}[t]
\centering
\includegraphics[width=0.88\textwidth]{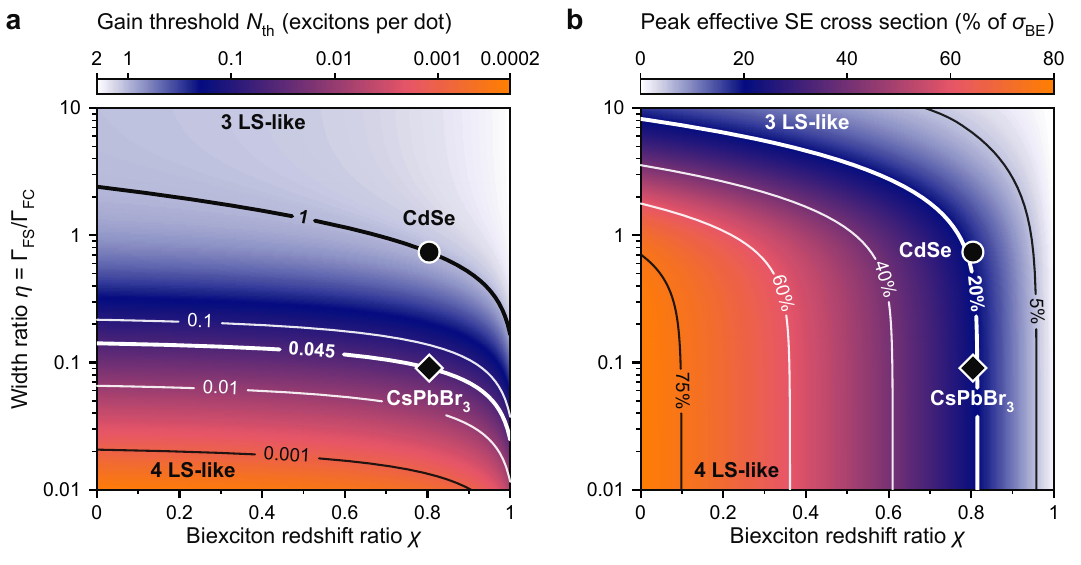}
\caption{\textbf{Spectral maps of material gain threshold and cross section. a,} Calculated minimum transparency occupancy as a function of biexciton redshift ratio \textit{$\chi$} and width ratio \textit{$\eta$} for a reference CsPbBr\textsubscript{3} line shape. The vertical axis is logarithmic. The thick contours mark 1.00 and 0.045 excitons per dot. \textbf{b,} Peak effective stimulated-emission cross section as a percentage of \textit{$\sigma$}\textsubscript{BE} on the same axes. The circle (CdSe/CdS/ZnS) and diamond (CsPbBr\textsubscript{3}) locate the measured thresholds and estimated peak effective cross sections on the model surfaces. Both materials lie near \textit{$\chi$} = 0.80 on the 20\% contour. Their effective width ratios are approximately 0.73 and 0.09, respectively. The three- and four-level labels indicate limiting regimes of the model.}
\end{figure*}

Figure 4a gives the lowest occupancy at which SE balances ground-state absorption and biexciton ESA anywhere in the probe window. Figure 4b gives the maximum of SE minus biexciton ESA over that window, normalized to the peak band-edge absorption cross section \textit{$\sigma$}\textsubscript{BE}. The width ratio $\eta=\Gamma_{\mathrm{FS}}/\Gamma_{\mathrm{FC}}$ compares electronic fine structure and Franck--Condon broadening. Small \textit{$\eta$} marks the vibronic four-level limit and large \textit{$\eta$} the electronic three-level limit. The redshift ratio $\chi=\Delta_{X_{\mathrm{E}}X_{\mathrm{A}}}/\delta_{\mathrm{SS}}$ compares the redshift of the \textit{X}\textsubscript{E} $\rightarrow$ \textit{X}\textsubscript{E}\textit{X}\textsubscript{A} absorption with the Stokes shift.

On the common CsPbBr\textsubscript{3} reference map, both materials lie near \textit{$\chi$} $\approx$ 0.80 on the 20\% cross-section contour. The transparency threshold of 0.045 excitons per dot in CsPbBr\textsubscript{3} gives \textit{$\eta$} $\approx$ 0.09, in the vibronic regime. The CdSe-based threshold of one exciton per dot gives \textit{$\eta$} $\approx$ 0.73, near the crossover. Independent line-shape and biexciton-redshift measurements would test these inferred coordinates.

At fixed \textit{$\chi$}, reducing \textit{$\eta$} lowers the threshold through the modelled reduction in ground-state reabsorption. As \textit{$\chi$} approaches unity, biexciton absorption overlaps emission and suppresses the gain per exciton. At \textit{$\eta$} = 0.05 and \textit{$\chi$} = 0.30, the model predicts transparency at 0.007 excitons per dot and a peak effective SE cross section of 64\% of \textit{$\sigma$}\textsubscript{BE} for the assumed line shape and oscillator strengths.

\heading{Discussion and outlook}

CsPbBr\textsubscript{3} and CdSe-based dots differ by about 22-fold in the occupancy required for transparency while attaining similar normalized gain cross sections. We attribute the threshold contrast to the state in which emission leaves the dot. In CsPbBr\textsubscript{3}, emission from the lattice-relaxed exciton can leave the ground state vibrationally excited. Relaxation out of this configuration would empty the lower laser level. In the ideal limit of negligible ground-state reabsorption and rapid emptying of the lower laser level, any nonzero exciton population can support material gain at energies where stimulated emission exceeds biexciton ESA. The experiment establishes a finite material transparency threshold. The depopulation time of the proposed lower vibronic level remains to be measured directly.

The model suggests an independent test of whether threshold and amplitude can be tuned separately. In a series of dots with similarly small \textit{$\eta$}, state-resolved measurements of the relaxed-exciton absorption \textit{X}\textsubscript{E} $\rightarrow$ \textit{X}\textsubscript{E}\textit{X}\textsubscript{A} and of the Stokes shift would determine \textit{$\chi$} independently of the gain. Measuring both transparency and peak cross section across that series would establish whether moving biexciton absorption out of the emission band preserves low-occupancy gain while increasing the amplification supplied by each excited dot.

\heading{{Materials and Methods.}}

We synthesized CsPbBr\textsubscript{3} quantum dots following a previously reported procedure \textsuperscript{\hyperlink{ref.32}{32}}. State-resolved optical pumping \textsuperscript{\hyperlink{ref.22}{22}} resonantly prepared the lowest absorbing exciton at the band edge. We followed its evolution by femtosecond transient absorption spectroscopy with a 20-fs instrument response. We modelled exciton--phonon coupling using a spin--boson Hamiltonian. The synthesis protocol, optical setup and derivation of the spectral line shapes are described in the Supplementary Information.

\heading{Acknowledgements}

P.K. acknowledges support from the Canada Foundation for Innovation, the Natural Sciences and Engineering Research Council of Canada and Sony. M.V.K. acknowledges support from the European Research Council under the European Union's Horizon 2020 programme (ERC Consolidator Grant SCALE-HALO, agreement no. 819740).

\heading{}

\heading{{References}.}
{\footnotesize
\begin{list}{}{\setlength{\leftmargin}{1.9em}\setlength{\labelwidth}{1.5em}\setlength{\labelsep}{0.4em}\setlength{\itemsep}{1pt}\setlength{\parsep}{0pt}\setlength{\topsep}{0pt}}
\item[\hypertarget{ref.1}{1.}] Klimov, V. I. V.; Mikhailovsky, A.; Xu, S.; Malko, A.; Hollingsworth, J.; Leatherdale, C. A.; Eisler, H.; Bawendi, M. G. Optical Gain and Stimulated Emission in Nanocrystal Quantum Dots, \textit{Science} \textbf{2000,} 290, (5490), 314.
\item[\hypertarget{ref.2}{2.}] Ahn, N.; Livache, C.; Pinchetti, V.; Klimov, V. I. Colloidal Semiconductor Nanocrystal Lasers and Laser Diodes, \textit{Chemical Reviews} \textbf{2023,} 123, (13), 8251--8296.
\item[\hypertarget{ref.3}{3.}] Park, Y.-S.; Roh, J.; Diroll, B. T.; Schaller, R. D.; Klimov, V. I. Colloidal quantum dot lasers, \textit{Nature Reviews Materials} \textbf{2021,} 6, (5), 382--401.
\item[\hypertarget{ref.4}{4.}] Jung, H.; Ahn, N.; Klimov, V. I. Prospects and challenges of colloidal quantum dot laser diodes, \textit{Nature Photonics} \textbf{2021,} 15, (9), 643--655.
\item[\hypertarget{ref.5}{5.}] Pietryga, J. M.; Park, Y. S.; Lim, J.; Fidler, A. F.; Bae, W. K.; Brovelli, S.; Klimov, V. I. Spectroscopic and Device Aspects of Nanocrystal Quantum Dots, \textit{Chem. Rev.} \textbf{2016,} 116, 10513.
\item[\hypertarget{ref.6}{6.}] García de Arquer, F. P.; Talapin, D. V.; Klimov, V. I.; Arakawa, Y.; Bayer, M.; Sargent, E. H. Semiconductor quantum dots: Technological progress and future challenges, \textit{Science} \textbf{2021,} 373, (6555), eaaz8541.
\item[\hypertarget{ref.7}{7.}] Geiregat, P.; Van Thourhout, D.; Hens, Z. A bright future for colloidal quantum dot lasers, \textit{NPG Asia Materials} \textbf{2019,} 11, (1), 41.
\item[\hypertarget{ref.8}{8.}] Geiregat, P.; Houtepen, A. J.; Sagar, L. K.; Infante, I.; Zapata, F.; Grigel, V.; Allan, G.; Delerue, C.; Van Thourhout, D.; Hens, Z. Continuous-wave infrared optical gain and amplified spontaneous emission at ultralow threshold by colloidal HgTe quantum dots, \textit{Nature Materials} \textbf{2018,} 17, (1), 35--42.
\item[\hypertarget{ref.9}{9.}] Wu, K.; Park, Y.-S.; Lim, J.; Klimov, V. I. Towards zero-threshold optical gain using charged semiconductor quantum dots, \textit{Nature Nanotechnology} \textbf{2017,} 12, (12), 1140--1147.
\item[\hypertarget{ref.10}{10.}] Ahn, N.; Livache, C.; Pinchetti, V.; Jung, H.; Jin, H.; Hahm, D.; Park, Y.-S.; Klimov, V. I. Electrically driven amplified spontaneous emission from colloidal quantum dots, \textit{Nature} \textbf{2023,} 617, (7959), 79--85.
\item[\hypertarget{ref.11}{11.}] Lim, J.; Park, Y.-S.; Klimov, V. I. Optical gain in colloidal quantum dots achieved with direct-current electrical pumping, \textit{Nature Materials} \textbf{2018,} 17, (1), 42--49.
\item[\hypertarget{ref.12}{12.}] Zenatti, D.; Kambhampati, P. Rewriting the Microscopic Framework for Optical Gain in Colloidal Quantum Dots, \textit{The Journal of Physical Chemistry C} \textbf{2026}.
\item[\hypertarget{ref.13}{13.}] Akkerman, Q. A.; Rainò, G.; Kovalenko, M. V.; Manna, L. Genesis, Challenges and Opportunities for Colloidal Lead Halide Perovskite Nanocrystals, \textit{Nat. Mater.} \textbf{2018,} 17, 394.
\item[\hypertarget{ref.14}{14.}] Kovalenko, M. V.; Protesescu, L.; Bodnarchuk, M. I. Properties and Potential Optoelectronic Applications of Lead Halide Perovskite Nanocrystals, \textit{Science} \textbf{2017,} 358, 745.
\item[\hypertarget{ref.15}{15.}] Dong, H.; Zhang, C.; Liu, X.; Yao, J.; Zhao, Y. S. Materials Chemistry and Engineering in Metal Halide Perovskite Lasers, \textit{Chem. Soc. Rev.} \textbf{2020,} 49, 951.
\item[\hypertarget{ref.16}{16.}] Mi, Y.; Zhong, Y.; Zhang, Q.; Liu, X. Continuou Wave Pumped Perovskite Lasers, \textit{Adv. Opt. Mater.} \textbf{2019,} 7, 1900544.
\item[\hypertarget{ref.17}{17.}] Yakunin, S.; Protesescu, L.; Krieg, F.; Bodnarchuk, M. I.; Nedelcu, G.; Humer, M.; Luca, G. D.; Fiebig, M.; Heiss, W.; Kovalenko, M. V. Low-Threshold Amplified Spontaneous Emission and Lasing from Colloidal Nanocrystals of Caesium Lead Halide Perovskites, \textit{Nat. Commun.} \textbf{2015,} 6, 8056.
\item[\hypertarget{ref.18}{18.}] Liu, Y.; Li, Y.; Gao, K.; Zhu, J.; Wu, K. Sub-single-exciton optical gain in lead halide perovskite quantum dots revealed by exciton polarization spectroscopy, \textit{Journal of the American Chemical Society} \textbf{2023,} 145, (47), 25864--25873.
\item[\hypertarget{ref.19}{19.}] Efros, A. L.; Rosen, M. The electronic structure of semiconductor nanocrystals, \textit{Annual Review of Materials Science} \textbf{2000,} 30, (1), 475--521.
\item[\hypertarget{ref.20}{20.}] Kambhampati, P. Multiexcitons in Semiconductor Nanocrystals: A Platform for Optoelectronics at High Carrier Concentration, \textit{J. Phys. Chem. Lett.} \textbf{2012,} 3, (9), 1182.
\item[\hypertarget{ref.21}{21.}] Kambhampati, P. Unraveling the structure and dynamics of excitons in semiconductor quantum dots, \textit{Acc. Chem. Res.} \textbf{2011,} 44, (1), 1.
\item[\hypertarget{ref.22}{22.}] Cooney, R. R.; Sewall, S. L.; Sagar, D. M.; Kambhampati, P. Gain Control in Semiconductor Quantum Dots via State-Resolved Optical Pumping, \textit{Phys. Rev. Lett.} \textbf{2009,} 102, (12), 4127404.
\item[\hypertarget{ref.23}{23.}] Cooney, R. R.; Sewall, S. L.; Sagar, D. M.; Kambhampati, P. State-resolved manipulations of optical gain in semiconductor quantum dots: Size universality, gain tailoring, and surface effects, \textit{J. Chem. Phys.} \textbf{2009,} 131, (16), 13.
\item[\hypertarget{ref.24}{24.}] Walsh, B. R.; Saari, J. I.; Krause, M. M.; Mack, T. G.; Nick, R.; Coe-Sullivan, S.; Kambhampati, P. Interfacial Electronic Structure in Graded Shell Nanocrystals Dictates Their Performance for Optical Gain, \textit{J. Phys. Chem. C} \textbf{2016,} 120, (34), 19409--19415.
\item[\hypertarget{ref.25}{25.}] Walsh, B. R.; Saari, J. I.; Krause, M. M.; Nick, R.; Coe-Sullivan, S.; Kambhampati, P. Controlling the Surface of Semiconductor Nanocrystals for Efficient Light Emission from Single Excitons to Multiexcitons, \textit{J. Phys. Chem. C} \textbf{2015,} 119, (28), 16383--16389.
\item[\hypertarget{ref.26}{26.}] Righetto, M.; Lim, S. S.; Giovanni, D.; Lim, J. W. M.; Zhang, Q.; Ramesh, S.; Tay, Y. K. E.; Sum, T. C. Hot carriers perspective on the nature of traps in perovskites, \textit{Nat. Commun.} \textbf{2020,} 11, (1), 2712.
\item[\hypertarget{ref.27}{27.}] Ghosh, A.; Palato, S.; Brosseau, P.; Tao, R.; Dirin, D. N.; Kovalenko, M. V.; Kambhampati, P. Coherent multi-dimensional spectroscopy reveals homogeneous lineshape dynamics in cspbbr3 quantum dots, \textit{ACS Nano} \textbf{2025,} 19, (29), 26843--26851.
\item[\hypertarget{ref.28}{28.}] Seiler, H.; Palato, S.; Sonnichsen, C.; Baker, H.; Socie, E.; Strandell, D. P.; Kambhampati, P. Two-dimensional electronic spectroscopy reveals liquid-like lineshape dynamics in CsPbI3 perovskite nanocrystals, \textit{Nat. Commun.} \textbf{2019,} 10, 4962.
\item[\hypertarget{ref.29}{29.}] Ghosh, A.; Strandell, D. P.; Kambhampati, P. A spectroscopic overview of the differences between the absorbing states and the emitting states in semiconductor perovskite nanocrystals, \textit{Nanoscale} \textbf{2023,} 15, (6), 2470.
\item[\hypertarget{ref.30}{30.}] Kambhampati, P. Learning about the Structural Dynamics of Semiconductor Perovskites from Electron Solvation Dynamics, \textit{The Journal of Physical Chemistry C} \textbf{2021,} 125, (43), 23571--23586.
\item[\hypertarget{ref.31}{31.}] Nagpal, P.; Ghosh, A.; Seiler, H.; Palato, S.; Kambhampati, P. Real-time formation of a Landau polaron, \textit{arXiv preprint arXiv:2602.24113} \textbf{2026}.
\item[\hypertarget{ref.32}{32.}] Akkerman, Q. A.; Nguyen, T. P.; Boehme, S. C.; Montanarella, F.; Dirin, D. N.; Wechsler, P.; Beiglböck, F.; Rainò, G.; Erni, R.; Katan, C. Controlling the nucleation and growth kinetics of lead halide perovskite quantum dots, \textit{Science} \textbf{2022,} 377, (6613), 1406--1412.
\end{list}}
\end{document}